\documentclass[aps,prl,reprint,unsortedaddress,superscriptaddress,amsmath,amssymb,longbibliography]{revtex4-2}
\usepackage[colorlinks=true, linkcolor=blue, citecolor=blue, urlcolor=blue]{hyperref}
\usepackage{graphicx}
\usepackage{orcidlink}

\graphicspath{{figures/}}

\newcommand{\su}{\mathrm{SU}(3)}
\newcommand{\MeV}{\,\mathrm{MeV}}

\newcommand{\kbarn}{\bar K N}

\newcommand{\itp}{\affiliation{Institute of Theoretical Physics, Chinese Academy of Sciences, Beijing 100190, China}}
\newcommand{\ucas}{\affiliation{School of Physical Sciences, 
University of Chinese Academy of Sciences, Beijing 100049, 
China}}

\newcommand{\bonn}{\affiliation{Helmholtz Institut f\"{u}r Strahlen- und Kernphysik and Cluster of Excellence  ``Color meets Flavor'', Universit\"{a}t Bonn, D-53115 Bonn, Germany}}
\newcommand{\bethe}{\affiliation{Bethe Center for Theoretical Physics, Universit\"{a}t Bonn, D-53115 Bonn, Germany}}

\newcommand{\scnt}{\affiliation{South China Center for Particle and Nuclear Physics, Southern Center for Nuclear-Science Theory (SCNT),\\ Institute of Modern Physics, 
Chinese Academy of Sciences, Huizhou 516000, China}}

\begin{document}

\author{Teng Ji\orcidlink{0000-0003-0366-1042}}
\email{teng@hiskp.uni-bonn.de}
\bonn\bethe

\author{Xiang-Kun Dong\orcidlink{0000-0001-6392-7143}}
 \email{xiangkun@hiskp.uni-bonn.de}
\bonn\bethe

\author{Feng-Kun~Guo\orcidlink{0000-0002-2919-2064}}
\email{fkguo@itp.ac.cn}
\itp\ucas\scnt

\author{Ulf-G. Mei{\ss}ner\orcidlink{0000-0003-1254-442X}}
\email{meissner@hiskp.uni-bonn.de}
\bonn\bethe

\title{From broken to exact symmetry:\\ Path-dependent multiplet assignments of hadron resonances}

\begin{abstract}
    Which hadrons in the physical world belong to the same symmetry multiplet? This is a fundamental question for  the classification of hadrons. Although there is no ambiguity for ground state hadrons, we will show that for resonances the answer can depend on how the symmetry is restored, even for a fully specified scattering amplitude.
    Taking the $\Lambda(1405)$, which has one broad and one narrow poles in the physical case, as an example, we identify the existence of exceptional points in the plane of the light and strange quark masses using a chiral unitary approach.
    At an exceptional point, two resonance poles merge into a double pole and the corresponding states coalesce, and a single circle around it interchanges the poles. Consequently, two paths from the physical point to the same SU(3) limit give opposite singlet and octet assignments for the broad and narrow poles. 
    In particular, the extrapolation of hadron resonance poles from the physical world to the chiral limit is also path dependent.
    This mechanism is rather general, and can affect the assignment of a wide range of hadron resonances to symmetry multiplets. It may also have far-reaching implications beyond hadron spectroscopy, whenever the identification of physical quantities relies on following individual branches of multivalued functions as parameters of the theory are varied.
\end{abstract}
\maketitle 

\noindent\textit{Introduction}---The classification of hadrons into SU(3) flavor multiplets was behind the eightfold way~\cite{Gell-Mann:1961omu, Gell-Mann:1962yej} and led to the invention of the quark model~\cite{Gell-Mann:1964ewy, Zweig:1964jf}. 
Thus, it is a fundamental question which hadrons in the physical world should be assigned to the same symmetry multiplet. 
While the assignments of ground-state hadrons are now well established, we will show here that those of resonances need not be unique and can depend on how the symmetric limit is reached from the physical world in which the symmetry is explicitly broken. 

Many candidates for hadrons beyond the conventional $q\bar q$ mesons and $qqq$ baryons of the quark model~\cite{Gell-Mann:1964ewy,Zweig:1964jf} appear as enhancements near two-hadron thresholds~\cite{Guo:2017jvc,Brambilla:2019esw}. A nearby threshold can distort the line shape, and the same resonance can produce different line shapes in different reactions~\cite{Dong:2020hxe, Zhang:2024qkg}. Conversely, two nearby poles, or better called two resonances, can contribute to a single peak and remain unresolved in a mass spectrum, well known as a two-pole structure~\cite{Meissner:2020khl}.
The $\Lambda(1405)$ has long served as a testbed of meson-baryon interaction and is a prime example of such a two-pole structure~\cite{Oller:2000fj, Jido:2003cb, Hyodo:2011ur,Hyodo:2020czb,Mai:2020ltx}, and we will use it to illustrate the issue. 

In 1959, low-energy $\kbarn$ scattering suggested a resonance just below threshold~\cite{Dalitz:1959dn}. Two years later, the peak now known as the $\Lambda(1405)$ was observed in the $\pi\Sigma$ mass spectrum~\cite{Alston:1961zzd}. Chiral coupled-channel calculations showed that meson--baryon interactions can generate this resonance dynamically~\cite{Kaiser:1996js,Oset:1997it,Oller:2000fj}. In this description, two nearby isoscalar poles contribute to the observed peak~\cite{Oller:2000fj,Jido:2003cb}. Both poles persist in more recent analyses, such as one-loop fits constrained by $\pi N$ and $KN$ phase shifts~\cite{Lu:2022hwm}, in an off-shell treatment through next-to-leading order~\cite{Xie:2026hpp}, and in a recent dynamical coupled-channel analysis of $K^-p$ reactions~\cite{Ronchen:2026ulw}. Their relative contributions to a measured line shape depend on how the reaction weights the $\pi\Sigma$ and $\kbarn$ channels~\cite{Jido:2003cb,He:2026mkf}. 

With the pole positions now constrained at both physical and lattice quark masses~\cite{Ikeda:2012au,Mai:2014xna,Sadasivan:2022srs,BaryonScatteringBaSc:2023zvt,BaryonScatteringBaSc:2023ori,Pittler:2025upn,Sucunza:2026ifd}, one can ask which SU(3) flavor multiplet each pole reaches as symmetry is restored. 
Following pole trajectories to a symmetric point along varying light quark masses is a widely used method of assigning hadrons to multiplets. Applications include SU(3) multiplet assignments for the $\Lambda(1405)$~\cite{Jido:2003cb,Bruns:2021krp}, light scalar and axial-vector mesons~\cite{Oller:2003vf,Roca:2005nm}, spin-$3/2$ baryon resonances~\cite{Sarkar:2004jh}, and open-charm scalar mesons~\cite{Albaladejo:2016lbb,Zhuang:2026lta}, as well as isospin assignments in the $D\bar D^*$ system~\cite{Dong:2026qbr}. 

There are different assignments of the two physical $\Lambda$ poles to SU(3) singlet and octet. 
Several analyses using unitarized chiral amplitudes associate the broader $\Lambda(1380)$ and the narrower $\Lambda(1405)$ to the singlet and an octet, respectively~\cite{Jido:2003cb,Bruns:2021krp,Zhuang:2024udv,Sucunza:2026ifd}. 
In Ref.~\cite{Guo:2023wes}, it is found that unitarizing the leading-order Weinberg--Tomozawa (WT) interaction gives the same assignment, which is, however, reversed upon including next-to-leading-order (NLO) contact terms.
Similar ambiguities arise when varying the interaction~\cite{vanBeveren:2003af,Owa:2025mep} or the number of colors~\cite{Roca:2008kr,Nagahiro:2011jn,Nawa:2011pz}.

Were the scattering amplitude and its quark-mass dependence completely fixed using experimental and lattice quantum chromodynamics (QCD) data, would the ambiguity of multiplet assignment disappear? The answer is {\it no}! 
We show that a single amplitude can give both assignments. 
To be specific, we consider the isospin symmetric case and use the four-channel amplitude with the WT and NLO contact couplings of Ref.~\cite{Guo:2023wes}. We will show that there are exceptional points (EPs) in the $(m_l,m_s)$ plane, with $m_l=(m_u+m_d)/2$ and $m_s$ the strange quark mass, and paths along varying light quark masses ($m_l$ and $m_s$) from the physical to SU(3) symmetric point on different sides of an EP will lead to different assignments.

\noindent\textit{Paths to the symmetry limit}---To illustrate how the multiplet assignment depends on the path of varying quark masses, we construct a chiral unitary amplitude using the WT and NLO contact terms of Ref.~\cite{Guo:2023wes}. In the isospin limit, two poles associated with the $\Lambda(1405)$ occur in the coupled-channel meson--baryon $S$-wave scattering amplitudes with strangeness $S=-1$, isospin $I=0$, and spin-parity $J^P=1/2^-$. In the channel basis $(\pi\Sigma,\kbarn,\eta\Lambda,K\Xi)$, the scattering amplitude $T$ and its pole condition read
\begin{align}
 T(z)&=[1-V(z)G(z)]^{-1}V(z),\\
 D(z)&=\det[1-V(z)G(z)]=0 ,
 \label{eq:pole}
\end{align}
respectively. Here, $z$ is the energy in the  center-of-mass (c.m.) frame, $V$ the interaction kernel, and $G$ the diagonal matrix of meson--baryon scalar two-point loops $G_i$ ($i=1,\ldots,4$) which need to take values at a given Riemann sheet of the complex $z$ plane. The kernel, subtraction prescription, and quark-mass dependence (for details, see the End Matter) fix the amplitude and the determinant $D(z)$ throughout the $(m_l,m_s)$ plane.

At physical quark masses, a broad pole $A$ is located at $z_A=(1417-165i)\MeV$ and a narrow pole $B$ at $z_B=(1413-16i)\MeV$. Both lie on the $(-+++)$ Riemann sheet, labeled by the signs of $\operatorname{Im}q_i$ in the channel order above, with $q_i$ the c.m. momentum in channel $i$.

To be specific, we choose an $\su$ symmetric point as in Ref.~\cite{Guo:2023wes} such that the common meson mass is $512\,\MeV$ and the meson--baryon threshold is $1801\,\MeV$. In this world, two bound states exist on the physical $(++++)$ sheet, a singlet at $1714\,\MeV$ and an octet at $1774\,\MeV$. 
The second octet appears as a virtual state at $1792\MeV$ on the $(----)$ sheet\footnote{In fact, in this case, only the $(----)$ sheet can be connected to the $(++++)$ sheet and all other sheets as all thresholds are degenerate; see recent discussion in Ref.~\cite{Pelaez:2026fmu}.}.
This octet has been associated with the $\Lambda(1670)$~\cite{Jido:2003cb}, denoted by $\Lambda(1680)$ in Ref.~\cite{Guo:2023wes}. 

\begin{figure*}[t]
    \centering
    \includegraphics[width=\textwidth]{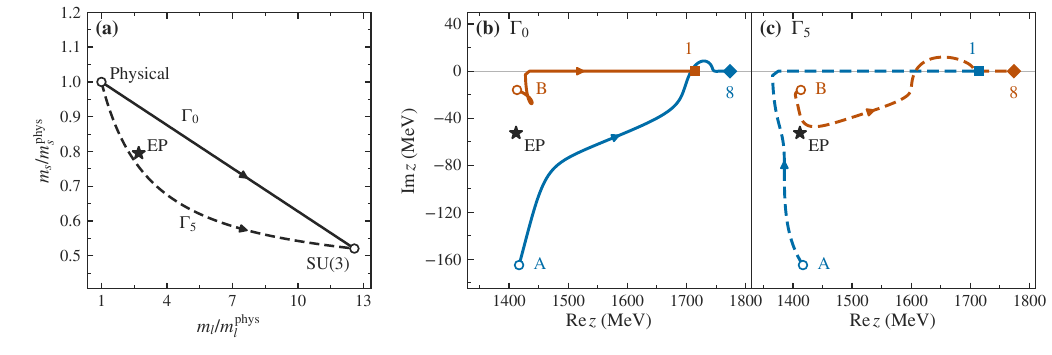}
    \caption{Flavor assignments using the WT+NLO amplitude as in Ref.~\cite{Guo:2023wes}. (a) Both quark-mass paths run from the physical point to the same $\su$ point, and the star marks the exceptional point between the two paths. (b),(c) Complex trajectories of the broad ($A$, blue) and narrow ($B$, orange) poles from their physical locations (open circles), with the stars marking the common pole position $z_{\rm EP}$ at the masses indicated by the star in (a). The arrows follow each path toward the symmetric limit. The square and diamond mark the singlet ($1$) and octet ($8$) bound states. Solid and dashed curves correspond to $\Gamma_0$ and $\Gamma_5$ defined in Eq.~(\ref{eq:paths}), respectively.}
    \label{fig:paths}
\end{figure*}
For convenience, we normalize the light- and strange-quark masses to their physical values, $x=m_l/m_l^{\rm phys}$ and $y=m_s/m_s^{\rm phys}$. Thus, the physical point is $(1,1)$ in the $(m_l,m_s)$ plane and the $\su$ point chosen above is $(X,Y)\simeq(12.6,0.521)$. We can define a path parameter $u=(x-1)/(X-1)$, which runs from 0 (physical) to 1 (symmetric). We consider the family of paths
\begin{equation}
 \Gamma_k:\quad y=y_k(u)=Y+(1-Y)\frac{1-u}{1+ku},
 \label{eq:paths}
\end{equation}
where $k$ is a dimensionless parameter and controls the slope of the path at the physical point. 
The path in Ref.~\cite{Guo:2023wes} keeps $m_l+m_s$ constant and corresponds to $\Gamma_0$ shown in Fig.~\ref{fig:paths}~(a), where another path $\Gamma_5$ is also shown. 
At the physical point, $m_s$ decreases six times as rapidly with increasing $m_l$ along $\Gamma_5$ as along $\Gamma_0$. 
Pole trajectories along the two paths are calculated.
As shown in Fig.~\ref{fig:paths}~(b) and (c), both paths connect the two physical poles to the same two bound states. Along $\Gamma_0$, the broad pole $A$ reaches the octet and the narrow pole $B$ reaches the singlet. Along $\Gamma_5$, the assignments are reversed.

\begin{figure*}[t]
 \centering
 \includegraphics[width=\textwidth]{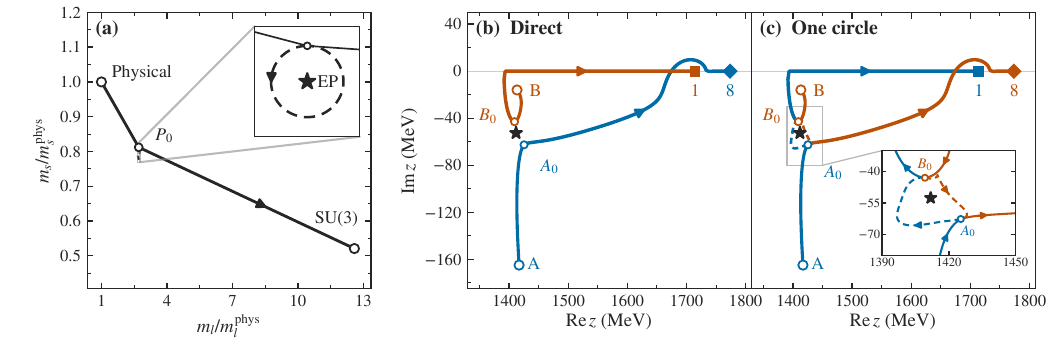}
 \caption{Effect of one turn around the EP on the flavor assignment. (a) Both paths follow the black line from the physical point through $P_0$ to the same $\su$ point, with the second path adding a circle around the EP starting and ending at $P_0$ (dashed curve). (b),(c) Trajectories of poles $A$ (blue) and $B$ (orange) in the complex energy plane without and with the circle, respectively, with the square and diamond denoting the singlet and octet bound states, respectively. The inset in (c) shows how the poles exchange their positions $A_0$ and $B_0$ at $P_0$ during the circle (dashed curves). Stars mark the EP in the respective planes. }
 \label{fig:exchange}
\end{figure*}

\noindent\textit{Why do the poles interchange?}---Two real energy levels cannot reverse their order without becoming degenerate~\cite{Nishibuchi:2025uvt}. 
For two resonances, however, their masses can cross while their widths remain different, or vice versa. For the two poles to coalesce in the complex energy plane at an EP such that two single poles merge into a double pole, both their masses and widths must coincide. This generally requires varying two independent real parameters, provided here by $m_l$ and $m_s$.

At an EP the two coinciding resonance states also become linearly dependent~\cite{Hern_ndez_2011,Heiss:2012dx}. 
Varying the parameters along a closed path encircling the EP can interchange the poles even though they remain distinct along the entire path~\cite{Hernandez:2006ruv,Pap:2018hoy}. Mode exchange around EPs has been observed in, e.g., microwave cavities, exciton-polariton billiards, and acoustic resonators~\cite{Dembowski:2001zz,Gao:2015cad,Tang:2021jsp} and used to transfer energy between mechanical modes~\cite{Xu:2016gkh}. For a massive scalar field around a Kerr black hole, two paths with the same endpoints can interchange the fundamental quasinormal mode and its first overtone~\cite{Cavalcante:2024swt,Cavalcante:2025abr}. 
EPs have also been predicted in the spectrum of neutral mesons in an imaginary magnetic field~\cite{Arifi:2026ume}.

Since the EP occurs when two poles coincide, to locate it, we solve $D=\partial_zD=0$ on the $(-+++)$ sheet, taking the energy derivative at fixed quark masses. We find 
\begin{align}
    (x_{\rm EP},y_{\rm EP})=(2.71,0.795).
\end{align}
The corresponding pion and kaon masses are $(M_\pi,M_K)_{\rm EP}=(224,457)\,\MeV$ and the common pole position is $z_{\rm EP}=(1412-53i)\,\MeV$. At these masses the $\pi\Sigma$ and $\kbarn$ thresholds lie at $1386$ and $1439\,\MeV$, respectively. The two poles therefore meet on the $(-+++)$ sheet at a location that can be directly accessed from the physical region across the cut between the first and second thresholds. 
We also checked that at $z_{\rm EP}$ we find $\partial_z^2D\ne0$ and thus the pole is indeed a double pole.

To see how this double pole affects the trajectories, consider the squared separation between the pole locations, $\Delta\equiv (z_A-z_B)^2$, which is unchanged under the interchange of $A$ and $B$. Let $\delta x\equiv x-x_{\rm EP}$ and $\delta y\equiv y-y_{\rm EP}$. 
Expanding $D(z)$ about the double zero in $z-z_{\rm EP}$, $\delta x$ and $\delta y$, keeping only the leading terms (which include terms linear in $\delta x$ and $\delta y$ and quadratic in $z-z_{\rm EP}$), and solving $D(z)=0$ for the two poles gives
\begin{equation}
 \Delta=4c_x\,\delta x+4c_y\,\delta y+
 \mathcal{O}(\delta x^2+\delta y^2),
 \label{eq:sqrt}
\end{equation}
where $c_a=-2(\partial_a D)/(\partial_z^2 D)$ for $a=x,y$. All derivatives are evaluated at the EP, with $z$ held fixed in $\partial_x D$ and $\partial_y D$. 
We find $c_x/c_y$ has both nonvanishing real and imaginary parts ($0.22+0.34i$ specifically) such that $c_x$ and $c_y$ are linearly independent over the reals. 
The nonvanishing imaginary part of this ratio implies that varying $m_l$ and $m_s$ moves $\Delta$ in two independent directions in the complex $z$ plane. 
The linear term in Eq.~(\ref{eq:sqrt}) vanishes only at $\delta x=\delta y=0$, so the EP is an isolated zero of $\Delta$. 
To leading order, a small circle centered on the EP in the $(x,y)$ plane maps onto an ellipse enclosing the origin in the $\Delta$ plane. 
As the quark masses make one circle around $(x_{\mathrm{EP}},y_{\mathrm{EP}})$, where the two poles coalesce, the phase of $\Delta$ therefore changes by $\pm2\pi$, and that of $z_A-z_B$ by $\pm\pi$. 
The pole separation changes sign, so each pole returns to the initial position of the other.
After two turns, each pole returns to its original position, but the corresponding resonance wave function may have acquired a geometric Berry phase~\cite{Dembowski:2004,Mailybaev:2005}.

In Fig.~\ref{fig:exchange}, we show how the flavor multiplet assignment gets changed. 
We follow the trajectories for poles $A$ and $B$ from the physical situation to an intermediate mass point $P_0$, where their locations are denoted by $A_0$ and $B_0$. Continuing directly to the symmetric point takes $A_0$ to the octet and $B_0$ to the singlet. If we first make one circle around the EP, the masses return to $P_0$ with the branch from $A$ now at $B_0$ and that from $B$ at $A_0$. The rest of the path is identical in the two calculations. Thus the pole that started at $A$ now reaches the singlet. A second turn restores the original assignment.

As we continuously deform the path $\Gamma_0$ into $\Gamma_5$ in Fig.~\ref{fig:paths}~(a), the multiplet assignments of $A$ and $B$ are reversed when the path passes through the EP, which occurs at $k\simeq 3.31$.
The broad pole reaches the octet at $k=2.95$ and the singlet at $k=3.55$. Note that at $x=x_{\rm EP}$ the kaon masses on these two paths differ by only $5\MeV$. 

\begin{figure}[t]
 \centering
 \includegraphics[width=\columnwidth]{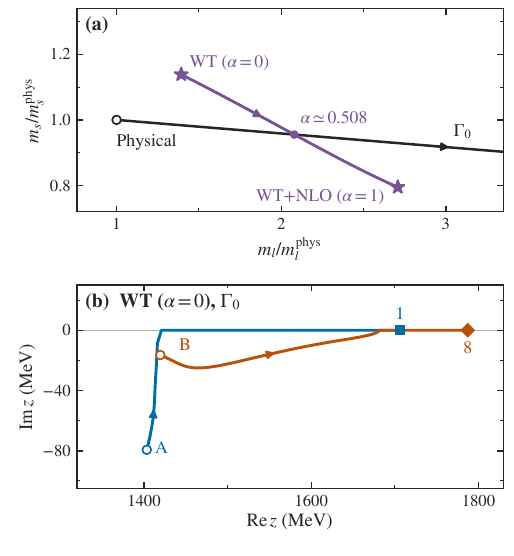}
 \caption{Effect of the NLO contact interaction along the fixed mass path $\Gamma_0$. (a) As the NLO strength $\alpha$ increases from zero (WT) to one (WT+NLO), the EP follows the purple curve between the stars and crosses $\Gamma_0$ at $\alpha\simeq0.508$. (b) In the WT amplitude the broad pole $A$ (blue) reaches the singlet (square) and the narrow pole $B$ (orange) reaches the octet (diamond). The WT+NLO trajectories on the same path are shown in Fig.~\ref{fig:paths}~(b).}
 \label{fig:strength}
\end{figure}

\noindent\textit{Dependence on the interaction}---The multiplet assignments can also reverse along a fixed quark-mass path if a change in the interaction moves the EP across that path. Along $\Gamma_0$, the broad pole reaches the singlet with the WT interaction alone [see Fig.~\ref{fig:strength}~(b)] and the octet when the NLO contact terms are included [see Fig.~\ref{fig:paths}~(b)]. 
We vary the strength $\alpha$ of the NLO contact terms from zero to one in $V=V_{\rm WT}+\alpha V_{\rm NLO}$. The pole trajectories reported in Ref.~\cite{Guo:2023wes} place the reversal between $\alpha=0.33$ and $0.66$. We find that the EP crosses $\Gamma_0$ within this interval, at $\alpha\simeq0.508$, as shown in Fig.~\ref{fig:strength}~(a). 

\begin{figure}[tb]
    \centering
    \includegraphics[width=\columnwidth]{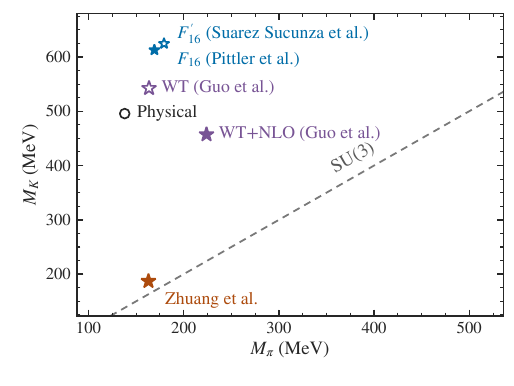}
    \caption{EPs in the $(M_\pi,M_K)$ plane. The open and filled purple stars correspond to the WT and WT+NLO interactions of Ref.~\cite{Guo:2023wes}, respectively, and mark the endpoints of the curve in Fig.~\ref{fig:strength}~(a). The filled and open blue stars correspond to $F_{16}$~\cite{Pittler:2025upn} and our approximation to $F_{16}’$~\cite{Sucunza:2026ifd}, respectively. The orange star shows the result using the parameters of Ref.~\cite{Zhuang:2024udv}. The circle marks the isospin-averaged physical point and the dashed line denotes $M_\pi=M_K$.}
    \label{fig:models}
\end{figure}
   
To check the robustness for the existence of such an EP and  how its location depends on the interaction, we consider three other chiral amplitudes including baryon-exchange terms. 
We employ the NLO chiral unitary amplitude of Ref.~\cite{Pittler:2025upn} obtained from a combined fit to experimental and lattice QCD data (denoted by $F_{16}$ therein). An updated fit, $F_{16}’$, including additional lattice data at the $\su$-symmetric point was reported in Ref.~\cite{Sucunza:2026ifd}. For the latter, we adjust the parameters to approximately reproduce the reported pole positions.
For the third amplitude we use the amplitude with central values of the fit parameters in Ref.~\cite{Zhuang:2024udv}. 
In all three amplitudes, we find an EP around which a single circle interchanges the two physical pole branches, as shown in Fig.~\ref{fig:models}.

For each amplitude in Fig.~\ref{fig:models}, if a given path connects the two physical poles to different $\su$ multiplets, their multiplet assignments can be reversed by making one circle around the EP in the quark-mass plane before following the same path to the $\su$-symmetric point.
More precise experimental and lattice QCD data can further constrain the scattering amplitude and its quark-mass dependence. However, if such an EP exists in QCD, as shown here, even the exact knowledge of the amplitude would not suffice to uniquely determine the multiplet assignments.

\begin{figure}[t]
    \centering
    \includegraphics[width=\columnwidth]{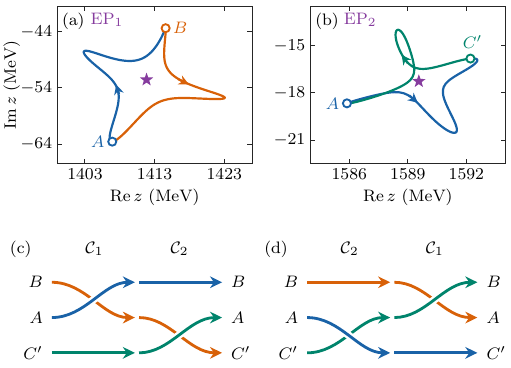}
    \caption{Non-Abelian permutations of three poles in the WT+NLO amplitude. (a),(b) Pole trajectories during one circuit around each EP marked by a star, with open circles marking the pole positions at the beginning of each circuit around the EP. 
    (c),(d) The permutations resulting from the two possible orders of the circuits $\mathcal C_1$ and $\mathcal C_2$, each starting and ending at the physical point. Here the arrows indicate the direction of continuation, and the colors identify the poles at the starting point.  The broad pole $A$ (blue) ends at $B$ in (c) and at the shadow pole $C'$ of $\Lambda(1670)$ in (d).}
    \label{fig:three}
\end{figure}

\noindent{\it More discussions---}In fact, there can be more than one EPs.
Returning to the WT+NLO amplitude, we find a second EP on the $(-+++)$ sheet at $(M_\pi,M_K)=(336,439)\MeV$. One of the two poles involved is a shadow pole of the $\Lambda(1670)$, which a pole associated with the same resonance but on a different Riemann sheet~\cite{Eden:1964zz}. At physical quark masses, this pole, denoted by $C'$ in Fig.~\ref{fig:three}, is located at $(1725-7i)\MeV$ on the $(-+++)$ sheet.
Let us consider two circuits $\mathcal C_1$ and $\mathcal C_2$ in the quark-mass plane, each starting and ending at the physical point and keeping $m_l<m_s$. As shown in Fig.~\ref{fig:three}, $\mathcal C_1$ goes once around the first EP and interchanges $A$ and $B$, whereas $\mathcal C_2$ goes once around the second EP and interchanges $A$ and $C'$. The $\Lambda(1670)$ pole on the $(---+)$ sheet returns to its original position after either circuit. Following $\mathcal C_1$ and then $\mathcal C_2$ takes $A$ to $B$, whereas reversing the order takes $A$ to $C'$. These two transpositions generate the non-Abelian group $S_3$~\cite{Pap:2018hoy,Tang:2021jsp}.

Chiral limit with  $m_l=m_s=0$ is also an SU(3) symmetric point. Does the choice of path also matter from the physical world to the chiral limit? 
The answer is yes. Using the same amplitude, we find a third EP at $(M_\pi,M_K)=(224,275)\MeV$ on the $(----)$ sheet. If we start from the shadow pole of $A$ on this sheet at physical quark masses, 
following two paths on opposite sides of the EP, two distinct octet poles are reached in the SU(3) chiral limit.

\noindent\textit{Summary and outlook}---It is a fundamental question for classification of hadron resonances to ask which ones in the physical world should be assigned to the same symmetry multiplet. 
In this Letter, we have addressed this question by taking the $\Lambda$ resonances with strangeness $S=-1$ and spin-parity $J^P=1/2^-$ as an example. We have shown that even for a fully specified scattering amplitude, the multiplet assignments can depend on how the symmetry is restored. 
The origin of the path dependence lies in the existence of EPs, where two poles of the amplitude coalesce into a double pole, in the light-quark mass $(m_l,m_s)$ plane.
We have shown that two monotonic paths passing on opposite sides of an EP lead to opposite singlet and octet assignments for the two poles of the $\Lambda(1405)$. We have also identified a second EP involving a shadow pole of the $\Lambda(1670)$. The permutations of the three poles induced by circuits around the two EPs do not commute. Furthermore, we have shown that the extrapolation of resonance poles from the physical world to the three-flavor chiral limit can also be path dependent.

The path dependence of multiplet assignments may be relevant to many other hadron resonances. Examples include the $K_1$ mesons~\cite{Roca:2005nm}, the $\Sigma(1670)$ and $\Xi(1820)$~\cite{Sarkar:2004jh,Ji:2024tyo}, the light scalar mesons~\cite{Oller:2003vf,Pelaez:2026fmu}, and the open-charm scalar and axial-vector mesons~\cite{Albaladejo:2016lbb,Zhuang:2026lta,Liang:2026hnt}. 
It would also be interesting to investigate whether EPs affect the identification of heavy-quark spin partners among the hidden-charm pentaquarks and charmed baryons~\cite{Du:2019pij,Nieves:2019kdh,Nieves:2019nol,Tolos:2013gta}.

More generally, EPs may affect our understanding of the origin of hadron resonances inferred from pole trajectories, e.g., by varying the interaction strength~\cite{Coito:2012vf}, the number of colors~\cite{Nagahiro:2011jn}, or the couplings between different channels~\cite{Cieply:2013sya,Asokan:2026zwa,He:2026vlf}. 
The same issue also arises for quantities defined at resonance poles, such as electromagnetic form factors~\cite{Sekihara:2010uz} and $\sigma$ terms~\cite{RuizdeElvira:2017aet}. 
More generally, whenever an identification relies on following an individual branch of a multivalued function as the theory parameters are varied, one should check whether all physically motivated paths to the same limit lead to the same result.

\bigskip
\begin{acknowledgements}
This work is supported in part by the National Natural Science Foundation of China (NSFC) under Grants
No. 12125507, No. 12447101, and No. 12647103; 
by the National Key R\&D Program of China under Grant No. 2023YFA1606703; by the Chinese Academy of (CAS) under Grant No. YSBR-101; by the Deutsche Forschungsgemeinschaft (DFG) under
Germany's Excellence Strategy---EXC 3107---Project-ID 533766364, and by the CAS President's International
Fellowship Initiative (PIFI) under Grant No.~2025PD0022. We used GPT-6.3 Astra to assist with the implementation of the numerical calculations and the literature review.
We have checked all calculations and take full responsibility for all results reported in this work.
\end{acknowledgements}

\bibliography{references}


\smallskip
\begin{center}\textbf{END MATTER}\end{center}
\twocolumngrid

\noindent\textit{Four-channel amplitude}---Following Ref.~\cite{Guo:2023wes}, we neglect the Born terms. For Figs.~\ref{fig:paths}--\ref{fig:strength}, we use the WT and NLO contact interactions. We take the symmetry-breaking couplings $b_0,b_D,b_F$ from Table~1 of that reference and the two-derivative couplings $d_1,\ldots,d_4$ from its Eq.~(20).

In each channel $i$, we denote the meson and baryon masses by $M_i$ and $m_i$, respectively, and the meson decay constant by $F_i$. In the isospin limit the $\kbarn$ and $K\Xi$ channels share the same $M_K$ and $F_K$. At each quark-mass point we use the same mean decay constant $F=(F_\pi+F_K+F_\eta)/3$ in all channels~\cite{Zhuang:2024udv} and the on-shell values of $M_\pi^2$ and $M_K^2$ in the symmetry-breaking terms. For the two-derivative NLO contact terms connecting channels $i$ and $j$, the relativistic $S$-wave projection gives the kinematic factor~\cite{Pittler:2025upn}
\begin{equation}
 \omega_i\omega_j+
 \frac{q_i^2q_j^2}{3(E_i+m_i)(E_j+m_j)}\,,
\end{equation}
where $E_i=\sqrt{m_i^2+q_i^2}$ and $\omega_i=z-E_i$ are the baryon and meson energies in the center-of-mass frame.

At each quark-mass point we impose $G_i(m_N)=0$ on the physical sheet in all channels. We use the nucleon mass $m_N$ at that point as the common subtraction energy, whereas Eq.~(10) of Ref.~\cite{Guo:2023wes} refers to the baryon mass $m_i$ in each channel. At the scale $\mu_i=m_i$, we obtain $a_i=(-0.70,-1.15,-1.21,-1.13)$ in the channel order of the text at physical quark masses and $a_i=-0.92$ in all four channels at the symmetric point.

We parametrize the quark-mass plane by the squared pion and kaon masses at LO,
\begin{equation}
    \begin{aligned}
 \mathring M_\pi^2 &= 2B_0 m_l=x \mathring M_{\pi*}^2,\\
 \mathring M_K^2 &= B_0 (m_l+m_s)=M_\pi^2/2+y(\mathring M_{K*}^2-\mathring M_{\pi*}^2/2),
\end{aligned}
\end{equation}
where the low-energy constant $B_0$ is related to the quark condensate in the chiral limit, and the subscript $*$ denotes evaluation at physical quark masses. 
At this point, the LO pion and kaon masses are $M_{\pi*}=125\MeV$ and $M_{K*}=443.4\MeV$, respectively; see Table~1 of Ref.~\cite{Guo:2023wes}.

We evaluate the meson masses and decay constants to one loop and the baryon masses to second order in the chiral expansion. We use the parameters in Table~1 of Ref.~\cite{Guo:2023wes} and the renormalized meson low-energy constants $10^3(L_4^r,L_5^r,L_6^r,L_7^r,L_8^r)=(-0.06,1.34,0.15,-0.448,0.94)$ at $\mu=770\MeV$. We use these chiral expressions directly, without adjusting the masses or decay constants at either endpoint. At physical quark masses they give $M_\pi=137.2\MeV$ and $M_K=495.8\MeV$. At $\mathring M_{\pi}= \mathring M_{K}=\mathring M_{K*}$ they give a common baryon mass of $1289\MeV$.

\end{document}